\documentclass{article}
\usepackage{rotating}
\usepackage{amsmath,amssymb}
\usepackage{graphicx}
\usepackage{geometry}
\usepackage{titlesec}
\usepackage{adjustbox}
\usepackage[numbers]{natbib}
\usepackage{ragged2e}
\usepackage{booktabs}
\usepackage{multirow}

\usepackage{caption}
\usepackage[colorlinks=true,linkcolor=blue,citecolor=blue]{hyperref}
\usepackage{ytableau}
\usepackage{float}

\makeatletter
\renewcommand\section{\@startsection{section}{1}{\z@}%
  {-3.5ex \@plus -1ex \@minus -.2ex}%
  {2.3ex \@plus .2ex}%
  {\centering\normalfont\Large\bfseries}}
\makeatother
\title{ Mass Spectrum and Magnetic Moments of Fully Light Tetraquark within the SU(6) Framework}
\author{
Geeta Sharma$^{1}$ and Alka Upadhyay$^{2}$\\[4pt]
Department of Physics and Material Science\\
Thapar Institute of Engineering and Technology\\
Patiala, Punjab-147004\\[2pt]
\text{geetu.bhardwaj14@gmail.com}
}
\date{}
\begin{document}
\maketitle
\justifying
\begin{abstract}
\setlength{\emergencystretch}{3em}
Despite significant theoretical interest, fully light tetraquarks have yet to be experimentally confirmed. Their study offers significant insights into the internal structure of exotic hadrons, so reliable predictions of their masses and electromagnetic properties are needed. In this work, fully light compact tetraquarks are studied in a diquark--antidiquark model based on SU(6) spin--flavor symmetry. Masses of the flavor-octet states are obtained from a generalized G\"ursey--Radicati mass formula whose parameters are fixed by a Markov chain Monte Carlo (MCMC) fit to 41 baryon masses, and the full posterior is propagated into the tetraquark masses. Among all the octet states, the largest splittings arise from the strange-quark content of the flavor wave functions, whereas the spin term raises the $6 \otimes \bar{6}$ states by 112~MeV from $S=0$ to $S=2$. Since the lightest state lies 229--239~MeV above $f_0(980)$ and $a_0(980)$, these states are not identified with the lightest scalar mesons. In addition, the magnetic moments of fully light tetraquarks are systematically evaluated in the spin--flavor basis, providing a direct probe of their internal structure. Although the two configurations $6\otimes3$ and $\bar3\otimes\bar6$ have the same $J^P=1^+$ values and, being charge conjugates of each other, identical masses for the neutral states, their magnetic moments carry opposite signs. Therefore, the internal spin-flavor structure of states with the same JP and mass can yet differ, and the magnetic moments provide a sensitive probe of this structure. Future experimental searches and lattice QCD investigations of totally light tetraquark may benefit from the current predictions.
\end{abstract}

\section{Introduction}
Quantum chromodynamics (QCD) is the theory that describes how quarks and gluons combine to form hadrons through the strong interaction. At low energies, QCD becomes non-perturbative, which makes direct calculations difficult. Lattice QCD has made significant progress, but exotic and multiquark states remain a challenge. The quark model proposed by Gell-Mann and Zweig describes conventional hadrons in terms of their quark content: mesons consist of a quark--antiquark pair ($q\bar q$), while baryons consist of three quarks ($qqq$)~\cite{gell1964schematic,zweig1964}. However, QCD does not restrict the number of quarks that can form a color-singlet state. More complex configurations, such as $qq\bar q\bar q$ (tetraquarks) and $qqqq\bar q$ (pentaquarks), are therefore allowed and are known as exotic or multiquark states. The tetraquark and pentaquark candidates found so far have been reviewed in Refs.~\cite{esposito2017multiquark,guo2018hadronic,brambilla2020xyz,chen2023updated}.Four-quark mesons were already examined in the 1970s, in particular for the light scalar mesons~\cite{jaffe1977multiquark}. In 2003, Belle observed the narrow $X(3872)$ in $B$ decays to $K\pi^{+}\pi^{-}J/\psi$~\cite{choi2003observation}. The state lies very close to a meson--meson threshold and did not fit the expected charmonium spectrum, so it was the first indication of states beyond the ordinary $q\bar q$ picture. A charged state that decays into charmonium provides stronger evidence, because its charge cannot come from a $c\bar c$ pair and must be carried by light quarks, which requires at least four quarks in total. Belle reported the first such charged charmonium-like candidate, $Z(4430)$, in 2008~\cite{choi2008observation}. Many more charged and neutral candidates were reported in subsequent experiments. CDF reported evidence for the narrow $Y(4140)$ in 2009~\cite{aaltonen2009evidence}, Belle observed the charged bottomonium-like states $Z_b(10610)$ and $Z_b(10650)$~\cite{bondar2012observation}, and BESIII and Belle found the $Z_c(3900)$~\cite{ablikim2013observation,liu2013study}. In 2014, LHCb confirmed the $Z(4430)$~\cite{aaij2014observation}. More recently, LHCb reported structures near 2.9~GeV in the $D^{-}K^{+}$ channel, which would be exotic since their minimal quark content is $\bar c\bar s ud$~\cite{aaij2020model}, and later observed a doubly charged open-charm tetraquark candidate with minimal quark content $c\bar s u\bar d$ and its neutral partner~\cite{aaij2023first}.
Although numerous tetraquark candidates have been reported, most of them contain one or more heavy quarks. In contrast, fully light tetraquark states remain experimentally unestablished, and no state in this sector has been confirmed as a tetraquark~\cite{shi20213}. The light scalar mesons $f_0(500)$, $K_0^{*}(700)$, $f_0(980)$ and $a_0(980)$~\cite{navas2024review} have long been considered possible four-quark candidates~\cite{jaffe1977multiquark,maiani2004new}, since their mass spectrum is difficult to accommodate in a simple $q\bar q$ nonet. Theoretical predictions of the masses and other properties of fully light tetraquark are therefore important for understanding their internal dynamics and for guiding future searches. The present study  concerned with fully light tetraquark candidates of the form $qq\bar q\bar q$. There are two common pictures of such a system. In the molecular picture, two mesons are loosely bound to each other, while in the compact picture a diquark and an antidiquark combine to form a single tightly bound state. Over the years, tetraquarks composed of $u$, $d$ and $s$ quarks have been investigated with different theoretical approaches. Zhao \textit{et al.} calculated the masses of the ground and first radially excited $qq\bar q\bar q$ states using a constituent quark model with a Cornell-like potential~\cite{zhao2022study}. Lodha and Rai studied the mass spectra of $S$- and $P$-wave diquark--antidiquark configurations in semirelativistic and nonrelativistic approaches and also calculated their decay properties~\cite{lodha2024investigation,lodha2025investigation}. Ebert, Faustov and Galkin investigated light tetraquarks and scalar mesons within a relativistic quark model based on diquark--antidiquark configurations ~\cite{ebert2009masses}, while Zou, Chen and Deng studied the tetraquark interpretation of light scalar mesons by incorporating a three-body force~\cite{fan2008three}. Santopinto and Galat\`a classified the $qq\bar q\bar q$ states according to their spin--flavor, color and spatial degrees of freedom and calculated the mass spectrum with a generalized Iachello mass formula~\cite{santopinto2007spectroscopy}. Although these studies have provided useful insights into light tetraquark spectroscopy, their mass predictions differ considerably. A notable difference appears in the predicted mass separation between the lowest $J=0$ and $J=2$ states: it is $505$--$547$~MeV in the work of Zhao \textit{et al.}~\cite{zhao2022study}, whereas Lodha and Rai obtain $807$~MeV in the non-relativistic and $996$~MeV in the semi-relativistic approach~\cite{lodha2024investigation}. Therefore, masses alone are not sufficient to distinguish between the possible tetraquark configurations or to reveal their internal structure, and another observable is needed. For this reason, the present work focuses on the magnetic moments. Since they depend on the charges and spins of the constituent quarks and on the way these spins are coupled, magnetic moments
can distinguish between different configurations and thus provide deeper
insight into the internal structure of fully light tetraquarks. Magnetic moments of heavy-flavor tetraquark states have been investigated using different theoretical approaches. Özdem studied the magnetic moments of vector hidden-charm tetraquarks using QCD light-cone sum rules~ \cite{ozdem2022magnetic}. Azizi and Özdem investigated the magnetic dipole moments of doubly heavy tetraquarks containing strange quarks \cite{azizi2023exploring}. At the same time, Mutuk calculated the masses and magnetic moments of doubly heavy tetraquarks using the diffusion Monte Carlo method \cite{mutuk2024masses}. In the present work, the fully light flavor-octet tetraquarks are studied in the compact diquark--antidiquark picture, and both their masses and their magnetic moments are calculated. Tetraquark states formed from a color-antitriplet diquark and a color-triplet antidiquark, $\bar3_c\otimes3_c$, are considered in the ground state with $L=0$. SU(6) spin--flavor symmetry is used to identify the allowed spin and flavor combinations, as described in Sec.~2. For the explicit wave functions, those of Santopinto and Galat\`a~\cite{santopinto2007spectroscopy} are adopted. The masses of the octet states with $J^P = 0^+, 1^+, 2^+$ are predicted using the Gürsey--Radicati mass formula (GR)~\cite{gursey1964spin,giannini2005new}, whose parameters are determined through an MCMC fit to 41 baryon masses~\cite{navas2024review}. In this approach, the intrinsic scatter $\sigma_{\mathrm{int}}$ is treated as a free parameter and determined directly from the data. The combined study of masses and magnetic moments thus provides a more complete picture of fully light tetraquarks and may guide future experimental and lattice QCD investigations.
The rest of the paper is organized as follows. Sec.~\ref{sec:diquark} presents the diquark--antidiquark model and the allowed spin and flavor configurations. Sec.~\ref{sec:mass spectrum} describes the generalized GR mass formula and the MCMC fit and Sec.~\ref{sec:analysis} analyzes the predicted masses and compares them with experiment and with other calculations. Sec.~\ref{sec:magnetic-formalism} presents the formalism and results for the magnetic moments. Finally, Sec.~\ref{sec:summary} summarizes the findings.

\section{Diquark-Antidiquark Model}
\label{sec:diquark}
A tetraquark system can be described through two different structural configurations. In the first picture, two quarks combine to form a diquark ($qq$), which further combines with an antidiquark ($\bar{q}\bar{q}$) to form a compact color-singlet state ($qq\bar{q}\bar{q}$). The second picture corresponds to a loosely
bound system of two mesons ($q\bar{q} + q\bar{q}$), commonly known as the molecular configuration. In the present work, we adopt the compact tetraquark configuration for investigation of the fully light tetraquark structure. Since the system consists of identical fermions, the total wave function must be antisymmetric under the exchange of any two fermions, in accordance with the Pauli exclusion principle. The tetraquark system is described as a product of its spatial, color, spin, and flavor degree of freedom:
\begin{equation}
\Psi =
\phi_{\rm space}\otimes
\zeta_{\rm color}\otimes
\chi_{\rm spin}\otimes
\eta_{\rm flavor}.
\end{equation}
In the present work, the ground-state tetraquark system with orbital angular
momentum $L = 0$ is considered; hence, the spatial wave function is symmetric
under the exchange of the two quarks. For the diquark, the color decomposition is
\begin{equation}
3_c\otimes 3_c=\bar 3_c\oplus 6_c,
\end{equation}
where $\bar 3_c$ is antisymmetric and $6_c$ is symmetric. Similarly, for the antidiquark,
\begin{equation}
\bar 3_c\otimes\bar 3_c=3_c\oplus\bar 6_c,
\end{equation}
where $3_c$ is antisymmetric and $\bar 6_c$ is symmetric. A color-singlet tetraquark can be formed from either $\bar 3_c\otimes 3_c$ or $6_c\otimes\bar 6_c$. In the present work, we choose the $\bar 3_c\otimes 3_c$ configuration,
\begin{equation}
\bar 3_c\otimes 3_c=1_c\oplus 8_c,
\end{equation}
This choice is motivated by the attractive one-gluon-exchange interaction within the $\bar 3_c$ diquark and the $3_c$ antidiquark. With a symmetric spatial part and an antisymmetric color part, the combined spin-flavor wave function of the diquark must be symmetric under the exchange of the two quarks. The same applies to the antidiquark, with its color and flavor states in the conjugate representations. The spin states of the diquark and antidiquark are described by the SU(2) spin symmetry. Since each constituent has spin $s=\frac{1}{2}$, the coupling of two quark or antiquark spins gives
\begin{equation}
\frac{1}{2}\otimes\frac{1}{2}=0\oplus 1.
\end{equation}
Thus, both the diquark and antidiquark can have spin $S_D,S_{\bar D}=0$ or $1$. The total spin of the tetraquark is obtained by coupling these two spins:
\begin{equation}
\vec{S}=\vec{S}_D+\vec{S}_{\bar D},
\end{equation}
which allows the total spin values $S=0,1,$ and $2$. To account for the required exchange symmetry of the total wave function, the spin and flavor degrees of freedom are combined within the SU(6) spin–flavor framework. The flavor and spin degrees of freedom of the diquark are separately classified according to
\begin{equation}
\overset{3}{\ydiagram{1}} \,\otimes\,
\overset{3}{\ydiagram{1}}
=
\overset{\bar{3}_f}{\ydiagram{1,1}}
\,\oplus\,
\overset{6_f}{\ydiagram{2}},
\qquad
\overset{2}{\ydiagram{1}} \,\otimes\,
\overset{2}{\ydiagram{1}}
=
\overset{S=0}{\ydiagram{1,1}}
\,\oplus\,
\overset{S=1}{\ydiagram{2}} .
\label{eq:young_flavor_spin}
\end{equation}
To satisfy the Pauli exclusion principle, we consider both spin and flavor combined together in a single spin-flavor framework. The group $SU(3)_f\otimes SU(2)_S$ is contained in $SU(6)_{sf}$, 
\begin{equation}
\overset{6}{\ydiagram{1}} \,\otimes\,
\overset{6}{\ydiagram{1}}
=
\overset{21_S}{\ydiagram{2}}
\,\oplus\,
\overset{15_A}{\ydiagram{1,1}} .
\end{equation}
By using Young tableaux these representations further decompose as
\begin{align}
{21}_{sf}
&\rightarrow
({6}_f,{1}_S)
\oplus
(\overline{{3}}_f,{0}_S),
\label{eq:su6_21}
{15}_{sf}
&\rightarrow
({6}_f,{0}_S)
\oplus
(\overline{{3}}_f,{1}_S).
\end{align}
where $21_{sf}$ is symmetric and $15_{sf}$ is antisymmetric under quark exchange. The symmetry requirement selects the symmetric $21_{sf}$ representation for the diquark in the $\overline{{3}}_c$ color configuration. Similarly, the antidiquark belongs to the conjugate $\overline{21}_{sf}$ representation. Consequently, the allowed diquark and antidiquark configurations are determined by their respective spin and flavor representations. Combining these configurations gives four possible diquark-antidiquark configurations, which are listed in Table~\ref{tab:basis_states}.
\subsection{Allowed configurations}
\label{sec:allowed}
Coupling the diquark spin $S_D$ and the antidiquark spin $S_{\bar D}$
to a total spin $S$ gives the possible spin values. With the spin basis
$\left|S_D S_{\bar D};S\right\rangle \equiv
\left|(qq)_{S_D}(\bar q\bar q)_{S_{\bar D}}\right\rangle_S$,
the allowed spin states are
\begin{equation}
\begin{aligned}
S=0:&\quad \left|00;0\right\rangle,\ \left|11;0\right\rangle,\\
S=1:&\quad \left|10;1\right\rangle,\ \left|01;1\right\rangle,\ \left|11;1\right\rangle,\\
S=2:&\quad \left|11;2\right\rangle.
\end{aligned}
\end{equation}
\begin{table}[H]
\centering
\caption{Allowed diquark-antidiquark configurations, with total spin $S$ and
the flavor multiplets they contain.}
\label{tab:basis_states}
\begin{tabular}{ccl}
\toprule
$(S_D,S_{\bar D})$ & $S$ & $F_D\otimes F_{\bar D}\rightarrow F$ \\
\midrule
$(0,0)$ & $0$ &
$\overline{\mathbf{3}}_f\otimes\mathbf{3}_f
\rightarrow \mathbf{1}_f\oplus\mathbf{8}_f$ \\
$(1,0)$ & $1$ &
$\mathbf{6}_f\otimes\mathbf{3}_f
\rightarrow \mathbf{8}_f\oplus\mathbf{10}_f$ \\
$(0,1)$ & $1$ &
$\overline{\mathbf{3}}_f\otimes\overline{\mathbf{6}}_f
\rightarrow \mathbf{8}_f\oplus\overline{\mathbf{10}}_f$ \\
$(1,1)$ & $0,1,2$ &
$\mathbf{6}_f\otimes\overline{\mathbf{6}}_f
\rightarrow \mathbf{1}_f\oplus\mathbf{8}_f\oplus\mathbf{27}_f$ \\
\bottomrule
\end{tabular}
\end{table}
The flavor combinations listed in Table~\ref{tab:basis_states} contain different SU(3) flavor multiplets, including the singlet, octet, decuplet, and 27-plet representations. Among these, in the present study, we focus on the octet sector. The corresponding flavor and spin wave functions are taken from Appendices A and B of
Ref.~\cite{santopinto2007spectroscopy} and are used to investigate the mass spectrum and magnetic moments of the tetraquark states.
\subsection{Mass Spectrum}
\label{sec:mass spectrum}
\begin{figure}[H]
\centering
\includegraphics[width=0.4\linewidth]{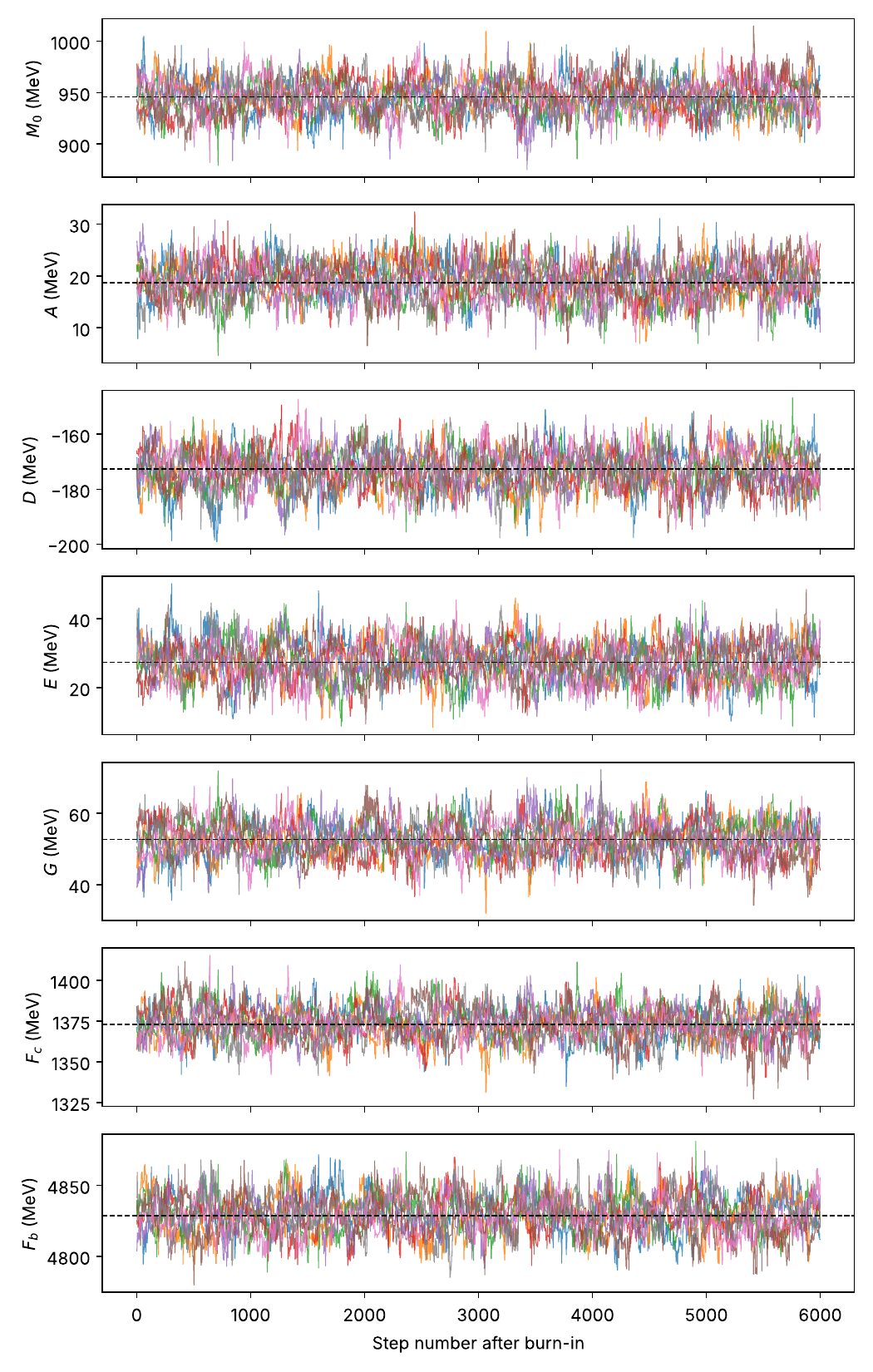}
\caption{8 of the 64 emcee walkers trace plots over 6000 post-burn-in steps. The posterior medians are indicated by dashed lines.}
\label{fig:trace}
\end{figure}

\begin{figure}[H]
\centering
\includegraphics[width=0.5\linewidth]{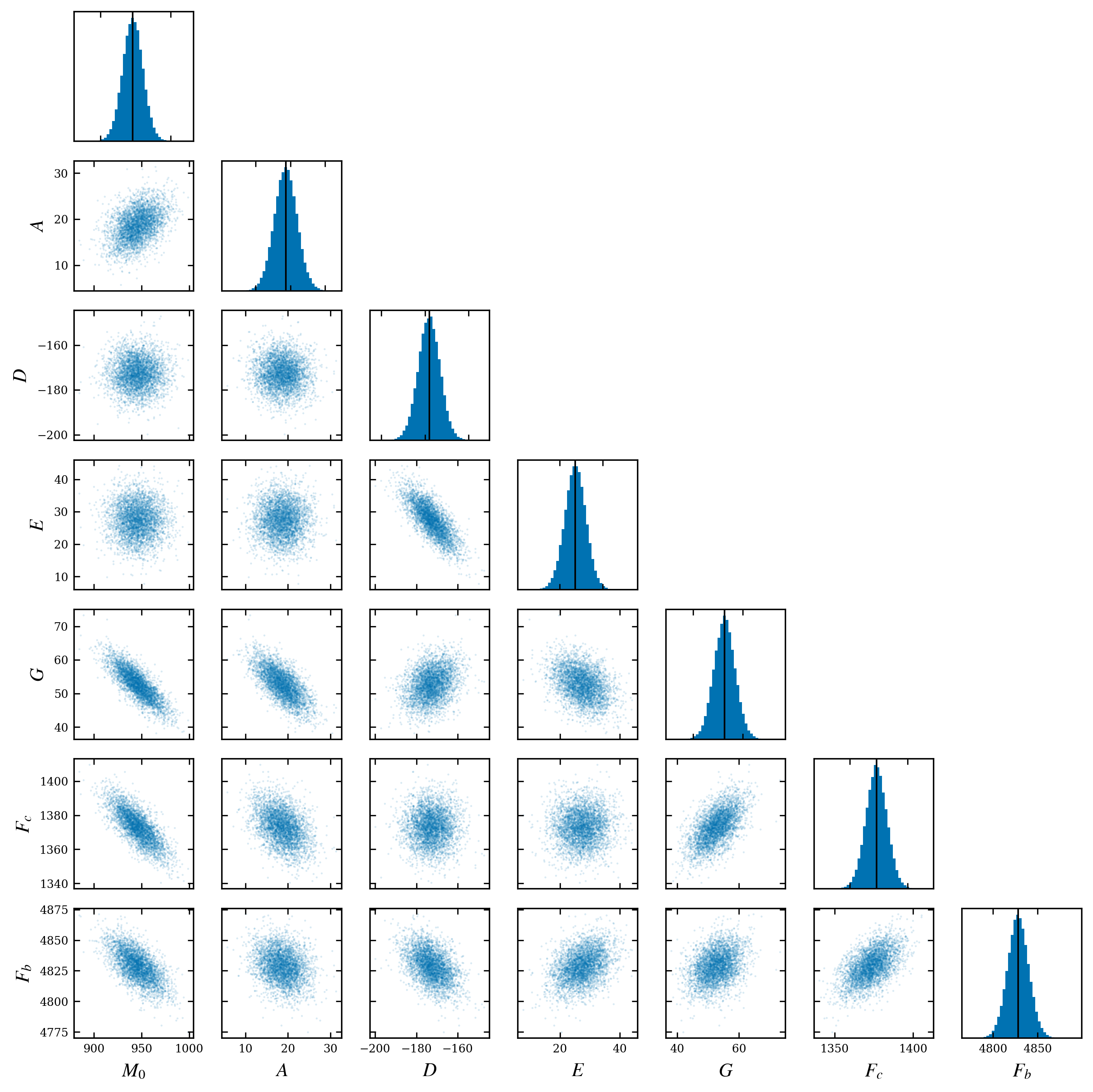}
\caption {Posterior distributions (diagonal) and pairwise correlations (lower triangle) for the seven parameters. The median of each marginal, shown as a vertical line, is the best-fit value in Table~\ref{parameters}}.
\label{fig:pairplot}
\end{figure}

The GR mass formula provides a phenomenological description of hadron masses in terms of their internal quantum numbers.
\begin{equation}
\begin{split}
M_{\rm GR} ={}& M_0 + A\,S(S+1) + D\,Y
 + E\Big[I(I+1)-\tfrac14 Y^2\Big]\\
 &+ G\,C_2(\mathrm{SU(3)}) + \sum_{i=c,b}F_iN_i ,
\end{split}
\label{eq:gr-tq}
\end{equation}
where $M_0$ is the scale parameter, $S$, $I$ and $Y$ are the spin, isospin and hypercharge, $C_2(\mathrm{SU(3)})$ is the quadratic Casimir invariant of SU(3) flavor, and $N_i$ counts the heavy quarks in the hadron. For fully light-quark ($u$, $d$, $s$) tetraquark states, $N_c=N_b=0$ and the heavy-quark term vanishes. In the octet, the $6\otimes3$ and $\bar3\otimes\bar6$ configurations are antiparticles of each other, and within $\bar3\otimes3$ and $6\otimes\bar6$ the $Y=+1$ states are the antiparticles of the $Y=-1$ states.
 Equation~(\ref{eq:gr-tq}) assumes that a strange antiquark shifts the mass
by the same amount as a strange quark, i.e.\ that $-D=172.6$~MeV applies to each strange and anti-strange quark. Early applications of the GR formula~\cite{gursey1964spin,giannini2005new} to multiquark states relied on a small set of baryon inputs; for example, Holma and Ohlsson fitted 21 baryon masses to predict pentaquark masses~\cite{holma2020phenomenological}. Gupta ~\cite{gupta2026probing} extended the input set to 41 experimentally established baryons~\cite{navas2024review} and fixed the seven parameters by $\chi^2$ minimization, assigning a uniform $0.5\%$ uncertainty to every mass. We use the same 41-baryon dataset~\cite{gupta2026probing} and fit it with an MCMC instead of fixing the uncertainty in advance. The MCMC finds an intrinsic scatter $\sigma_{\rm int} = 20.1$~MeV directly from the data rather than an assumed precision, and the best-fit parameters reproduce the 41 masses.
In addition, MCMC gives the full eight-dimensional posterior (the seven formula parameters and $\sigma_{\rm int}$), not just a linearized covariance matrix. This is important because some parameters are strongly correlated: $D$ with $E$, and $M_0$ with $G$ (Fig.~\ref{fig:pairplot}). When we propagate the full posterior through the mass formula, these correlations are carried into the tetraquark mass uncertainties in Table~\ref{tab:octet}. A fixed-uncertainty $\chi^2$ fit ~\cite{gupta2026probing} does so only approximately, through a linearized covariance matrix. We checked convergence with the Gelman--Rubin diagnostic $\hat{R}$~\cite{gelman1992inference,brooks1998markov}. All parameters have $\hat{R}<1.01$ ($1.006$--$1.009$), so the posterior is well sampled. Fig~\ref{fig:trace} and~\ref{fig:pairplot} show the resulting chains and posterior distributions.
\begin{table}[H]
\centering
\caption{Best-fit parameters of the generalized GR mass formula (MCMC method).}
\label{parameters}
\begin{tabular}{cc}
\toprule
Parameter & Value (MeV) \\
\midrule
$M_0$ & $945.98 \pm 14.41$ \\
$A$   & $18.69 \pm 3.21$ \\
$D$   & $-172.60 \pm 6.24$ \\
$E$   & $27.32 \pm 4.88$ \\
$G$   & $52.68 \pm 4.25$ \\
$F_c$ & $1373.01 \pm 9.14$ \\
$F_b$ & $4828.44 \pm 11.81$ \\
\bottomrule
\end{tabular}
\end{table}
The intrinsic scatter is $\sigma_{\rm int} = 20.1$~MeV, and the fit reproduces the 41 baryon masses with an rms residual of $18.1$~MeV. Thus, the formula describes the input baryons to within about $20$~MeV.
Using these parameters, we calculate the masses of the fully light tetraquark octet states for $S=0,1,2$; the results are summarized in Table~\ref{tab:octet}.

\begin{table}[H]
\centering
\renewcommand{\arraystretch}{1.1}
\small
\caption{Predicted masses of the light-flavor octet tetraquark states, obtained by propagating the MCMC posterior samples
(parameters of Table~\ref{parameters}) through Eq.~(\ref{eq:gr-tq}). The flavor wavefunctions are those of
Ref.~\cite{santopinto2007spectroscopy}. The quoted uncertainty is the half-width of the 16--84\% posterior interval (parameter uncertainty only); adding the intrinsic scatter $\sigma_{\rm int}=20.1$~MeV in quadrature gives a total uncertainty of 21.5--29.1~MeV.}
\label{tab:octet}
\begin{tabular}{cccc}
\toprule
Config. & $I$ & $Y$ & Mass (MeV) \\
\midrule
\multicolumn{4}{l}{\textbf{$S=0$,\; $J^P=0^+$}} \\
\addlinespace[2pt]
\multirow{3}{*}{$\bar3\otimes3$} & $1/2$ & $\pm1$  & $1290.32\pm8.25$ \\
 & $0$ & $0$  & $1219.06\pm7.62$ \\
 & $1$ & $0$  & $1503.75\pm17.65$ \\
\cmidrule(lr){1-4}
\multirow{3}{*}{$6\otimes\bar6$} & $1/2$ & $\pm1$ & $1428.34\pm11.58$ \\
 & $0$ & $0$ &  $1495.26\pm12.71$ \\
 & $1$ & $0$ &  $1227.60\pm9.68$ \\
\midrule
\multicolumn{4}{l}{\textbf{$S=1$,\; $J^P=1^+$}} \\
\addlinespace[2pt]
\multirow{4}{*}{$6\otimes3$} & $1/2$ & $+1$  & $1327.55\pm8.71$ \\
 & $1/2$ & $-1$ &  $1557.78\pm14.62$ \\
 & $0$ & $0$ &  $1486.55\pm11.86$ \\
 & $1$ & $0$ &  $1311.02\pm11.04$ \\
\cmidrule(lr){1-4}
\multirow{4}{*}{$\bar3\otimes\bar6$} & $1/2$ & $+1$  & $1557.78\pm14.62$ \\
 & $1/2$ & $-1$ & $1327.55\pm8.71$ \\
 & $0$ & $0$ &  $1486.55\pm11.86$ \\
 & $1$ & $0$ &  $1311.02\pm11.04$ \\
\cmidrule(lr){1-4}
\multirow{3}{*}{$6\otimes\bar6$} & $1/2$ & $\pm1$ & $1465.68\pm11.93$ \\
 & $0$ & $0$ &  $1532.61\pm13.07$ \\
 & $1$ & $0$ &  $1264.99\pm9.98$ \\
\midrule
\multicolumn{4}{l}{\textbf{$S=2$,\; $J^P=2^+$}} \\
\addlinespace[2pt]
\multirow{3}{*}{$6\otimes\bar6$} & $1/2$ & $\pm1$ & $1540.41\pm20.27$ \\
 & $0$ & $0$ &  $1607.33\pm21.02$ \\
 & $1$ & $0$ &  $1339.65\pm18.91$ \\
\bottomrule
\end{tabular}
\vspace{10pt}
\begin{minipage}{0.92\linewidth}
\footnotesize
\textit{Note.} The $6\otimes3$ and $\bar3\otimes\bar6$ configurations are particle and antiparticle of each other: charge conjugation maps one into the other and reverses $Y$, so the corresponding masses must coincide. For $S=1$, the $6\otimes3$ states with $(I,Y)=(\tfrac12,+1)$ and $(\tfrac12,-1)$ are the antiparticles of the $\bar3\otimes\bar6$ states with $(\tfrac12,-1)$ and $(\tfrac12,+1)$, and have the same masses, $1327.55$ and $1557.78$~MeV; the $Y=0$ states are likewise degenerate ($1486.55$ and $1311.02$~MeV). The configurations $\bar3\otimes3$ and $6\otimes\bar6$ contain both a state and its antiparticle: the $Y=+1$ states are the antiparticles of the $Y=-1$ states and are degenerate (the $Y=\pm1$ rows).
\end{minipage}
\end{table}
\subsection{Mass spectrum analysis and discussion}
\label{sec:analysis}
\begin{figure}[H]
\centering
\includegraphics[width=0.95\textwidth]{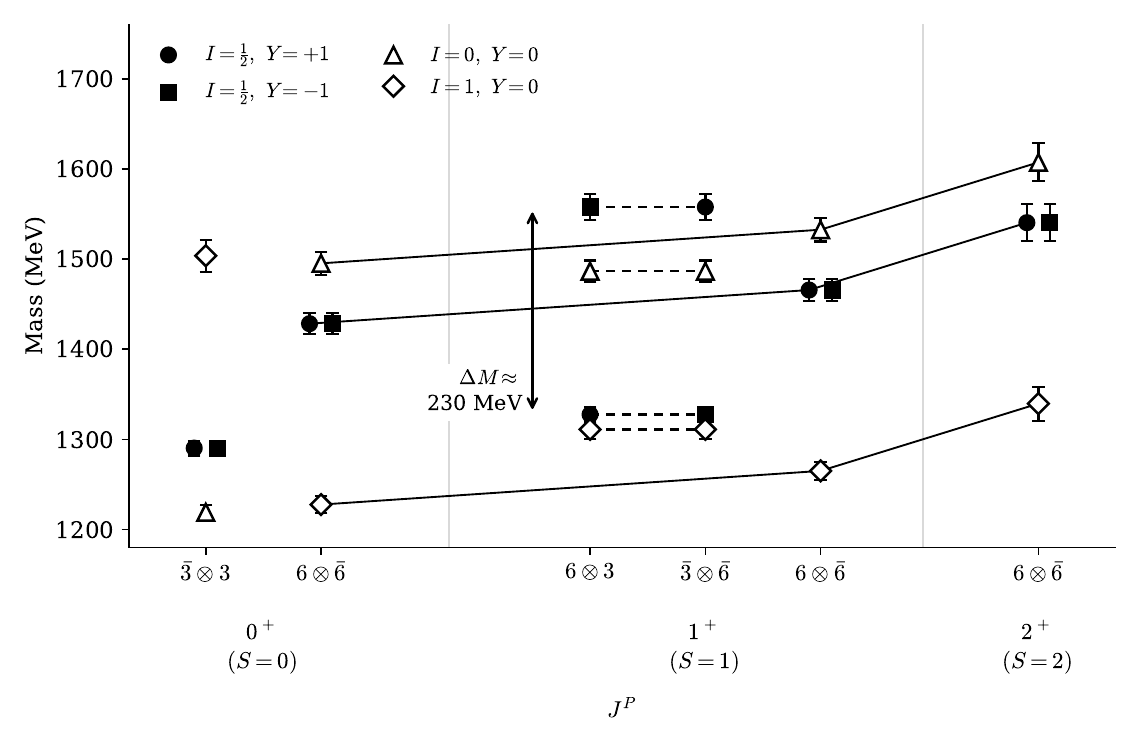}
\caption{Predicted octet tetraquark masses for $J^P=0^+,1^+,2^+$. Solid lines join the $6\otimes\bar6$ states across spin, and dashed lines join the charge-conjugate partners $6\otimes3$ and $\bar3\otimes\bar6$. The arrow marks the splitting between the $Y=-1$ and $Y=+1$ states with $I=\tfrac12$ of $6\otimes3$ configuration.}
\label{fig:spectrum}

\end{figure}

The predicted masses of the fully light octet tetraquarks for $S=0,1,2$ are given in Table~\ref{tab:octet} and plotted in Fig.~\ref{fig:spectrum}. The four octet members, $(I, Y) = (\tfrac12, +1)$, $(0, 0)$, $(1, 0)$ and $(\tfrac12, -1)$, have masses ranging from 1219.06 to 1607.33~MeV. In $\bar3\otimes3$ and $6\otimes\bar6$, the $Y=+1$ and $Y=-1$ states have the same mass and are listed together in Table~\ref{tab:octet}. The lightest state, $1219.06\pm7.62$~MeV, is the $(0,0)$ member of $\bar3\otimes3$ with $J^P=0^+$. Since the mass depends on $S$, $I$, $Y$, which are the same for a state and its antiparticle, charge-conjugate states have the same mass. The predicted masses are compared with the experimental light scalar mesons \cite{navas2024review} and with the theoretical studies of Lodha and Rai \cite{lodha2025investigation} and Zhao et al.\ \cite{zhao2022study}, and the dependence of the mass on the spin is examined. The comparison highlights several significant observations:
\begin{itemize}
\item \textbf{Experimental data (light scalar mesons):} The light scalar mesons $K_0^*(700)$, $a_0(980)$ and $f_0(980)$ have masses of $845\pm17$, $980\pm20$ and $990\pm20$~MeV \cite{navas2024review}. The predicted $0^+$ states, with masses of 1219.06--1503.75~MeV, lie above these mesons, and the lightest of them is 229.1~MeV above $f_0(980)$. The states $K_0^*(1430)$ and $a_0(1450)$, with masses of $1425\pm50$~MeV \cite{navas2024review} and about 1450~MeV, lie inside this range. The predicted masses therefore define a window of 1.22--1.61~GeV in which fully light octet tetraquarks with $J^P=0^+,1^+,2^+$ are expected, which may guide experimental searches.
\item \textbf{Comparison with theoretical studies:} Lodha and Rai \cite{lodha2025investigation} calculated the masses of light-strange tetraquarks, $sq\bar s\bar q$ and $ss\bar q\bar q$ with $q=u,d$, in the diquark--antidiquark picture, using a Cornell-like potential in a semi-relativistic (SR) and in a non-relativistic (NR) framework. Their $1S$ states are built from a spin-1 diquark and a spin-1 antidiquark in the $3\otimes\bar3$ color configuration, and the coupling to $S=0,1,2$ gives $J^{PC}=0^{++},1^{+-},2^{++}$. For $sq\bar s\bar q$ the masses are 1563, 1734 and 2077~MeV (SR) and 1760, 1918 and 2236~MeV (NR), and those of $ss\bar q\bar q$ differ by at most 11~MeV. In the SU(6) scheme used here, a spin-1 diquark in the color antitriplet is symmetric in flavor, so the counterparts of these states are the $6\otimes\bar6$ states of Table~\ref{tab:octet}, which also exist at $S=0,1,2$. Their states have a definite quark content, whereas the octet states are isospin multiplets, so the comparison is an indication and not a state-by-state identification.
At $J=0$, the SR mass of 1563~MeV is only 4.3\% and 8.6\% above the $(0,0)$ and $(\tfrac12,\pm1)$ masses of 1495.26 and 1428.34~MeV, whereas the NR mass of 1760~MeV is 15.0\% and 18.8\% above them. The difference grows with the spin, to 11.6--15.5\% (SR) and 20.1--23.6\% (NR) at $J=1$, and to 22.6--25.8\% (SR) and 28.1--31.1\% (NR) at $J=2$. A part of this growth is the spin splitting. In the present formula the spin term $AS(S+1)$ raises a $6\otimes\bar6$ multiplet by 112.1~MeV from $S=0$ to $S=2$, whereas in their potential model, where the spin--spin interaction depends on the constituent masses, the masses rise by 514 (SR) and 476~MeV (NR) from $J=0$ to $J=2$. The SR masses are therefore close to the present ones at $J=0$, and the larger spin splitting makes the two calculations differ more at higher $J$.
Zhao et al.\ \cite{zhao2022study} calculated the masses of $qq\bar q\bar q$ tetraquarks containing $u$ and $d$ quarks, with isospin $I=0,1,2$, in a constituent quark model with a Cornell-like potential and a one-gluon-exchange spin--spin coupling. Their $1S$ masses are 1431, 1676, 1812 and 2041~MeV for $J=0$, 1678--1875~MeV for $J=1$, and 1936 and 1978~MeV for $J=2$. Their $J=0$ states are mixtures of the color--spin configurations $\bar3\otimes3$ and $6\otimes\bar6$. These states contain no strange quark and are not labeled by hypercharge, so only the mass ranges can be compared. For $J=0$, their lowest mass of 1431~MeV lies inside the present range of 1219.06--1503.75~MeV. For $J=1$
and $J=2$, their masses are 120.2--317.2~MeV and 328.7--370.7~MeV above the heaviest present states. This shows the same trend as for Lodha and Rai, since their lowest $J=2$ state is 505--547~MeV above their lowest $J=0$ state, whereas the spin splitting in the present formula is 112~MeV.

\item \textbf{Spin dependence:-} The spin enters the mass only through $AS(S+1)$, which equals $0$, $2A$ and $6A$ for $S=0,1,2$. With $A=18.69$~MeV, every multiplet is therefore expected to rise by about 37.4~MeV from $S=0$ to $S=1$ and by a further 74.8~MeV to $S=2$. This can be followed in Fig.~\ref{fig:spectrum} for the three $6\otimes\bar6$ multiplets, which are the only ones present at all three spins and are joined by the solid lines. In Table~\ref{tab:octet} they rise by 37.34--37.39~MeV and then by 74.66--74.73~MeV, 112.0--112.1~MeV in all. The three lines are parallel and never cross, so the order $(1,0)<(\tfrac12,\pm1)<(0,0)$ is the same at each spin. Because the shift is the same for all of them, it is a larger fraction of the lighter masses: 9.1\% for $(1,0)$ against 7.5\% for $(0,0)$. The uncertainty grows with the spin, from 0.6--1.2\% at $S=0$ to 1.3--1.4\% at $S=2$, since the uncertainty of $6A$ (19.3~MeV) is three times that of $2A$ (6.4~MeV).

\item \textbf{Mass splitting:-} At a fixed spin, the multiplets are separated by the strangeness and isospin terms of Eq.~\eqref{eq:gr-tq} , with the strangeness term giving the larger contribution. For example, the $(I,Y)=(1,0)$ state of $\bar3\otimes3$ lies 284.70~MeV above its $(0,0)$ state. About 230.1~MeV of this difference arises from the larger strange-quark content of the $(1,0)$ flavor wave function, while the remaining 54.6~MeV comes from the isospin term. In the same way, the arrow in Fig.~\ref{fig:spectrum} shows that the $Y=-1$ state of $6\otimes3$ is 230.23~MeV heavier than the $Y=+1$ state, as it contains more strange quarks and antiquarks. Together, the states at a given spin are spread over 268--293~MeV. It is important to note that the mass difference between various multiplets does not represent a difference between a state and its antiparticle. The configurations $6\otimes3$ and $\bar3\otimes\bar6$ have identical masses due to charge conjugation, as shown by the dashed lines. In a similar manner, the $Y=\pm1$ states of $\bar3\otimes3$ and $6\otimes\bar6$ configurations are degenerate.
\end{itemize}

\subsection{Magnetic moment formalism}
\label{sec:magnetic-formalism}
The magnetic moment is an important characteristic of a particle, as it determines its behavior in an external magnetic field. For a composite particle, it depends on the charges, masses, and spin orientations of its constituents and therefore provides valuable insight into the internal structure of a hadron. In this study, we examine the magnetic moments of fully light tetraquark states within the compact diquark--antidiquark model. The magnetic dipole moment of the tetraquark is obtained by summing the contributions of all the quarks and antiquarks it contains. For the $i$-th constituent, the magnetic moment operator along the $z$-axis is
\begin{equation}
  \hat\mu_i = \frac{e_i}{2m_i}\left(L_{iz} + \sigma_{iz}\right),
  \label{eq:mu-i}
\end{equation}
where $e_i$, $m_i$, $L_{iz}$, and $\sigma_{iz}$ denote the electric charge, effective (constituent) mass, orbital angular momentum projection, and spin-projection operator of the $i$-th quark or antiquark, respectively. For ground-state configurations ($L=0$), the orbital contribution vanishes and the magnetic moment arises solely from the spins of the constituents. The total magnetic moment operator for the four constituents then reduces to
\begin{equation}
  \hat\mu = \sum_{i=1}^{4} \hat\mu_i
          = \sum_{i=1}^{4} \frac{e_i}{2m_i}\,\sigma_{iz}.
  \label{eq:mu-sum}
\end{equation}
The magnetic moment of a tetraquark state is obtained as the expectation value of this operator in the corresponding compact tetraquark spin--flavor wavefunction $\Psi_T$,
\begin{equation}
  \mu_T = \langle \Psi_T | \hat\mu | \Psi_T \rangle.
  \label{eq:mu-T}
  \end{equation}
Each quark contributes $+\mu_q$ if its spin is up and $-\mu_q$ if it is down, with $\mu_{\bar q}=-\mu_q$ for antiquarks. Analytical expressions and corresponding numerical results are presented in Table~\ref{tab:magmom-all} obtained by applying the magnetic moment operator to different spin-flavor combinations of the fully light octet tetraquark. We apply this procedure to fully light tetraquarks belonging to the flavor octet. To illustrate the calculation, we consider one representative state with isospin $I=1$, $I_3=+1$ and hypercharge $Y=0$, corresponding to an electric charge of $+1$. We take the spin configuration with $J=1$ and $J_z=+1$, in which the diquark has spin 1, and the antidiquark has spin 0. The flavor and spin states are chosen such that the total wavefunction of the tetraquark system must be antisymmetric Table~\ref{tab:basis_states}. The flavor wavefunction \cite{santopinto2007spectroscopy} belongs to the octet $[8]_F$ with isospin $I=1$ and hypercharge $Y=0$ ,
\begin{equation}
  |[8]_F;\,I=1,\,Y=0\rangle \equiv |F\rangle = \frac{1}{2\sqrt{3}}\Big[
  -2\,uu\bar u\bar d + 2\,uu\bar d\bar u
  - us\bar d\bar s + us\bar s\bar d
  - su\bar d\bar s + su\bar s\bar d \Big],
  \label{eq:flavor-wf}
\end{equation}
The spin wavefunction is the triplet $[3]_S$ with $J=1$ and $J_z=+1$. Here the first two arrows form a spin-1 diquark and the last two form a spin-0 antidiquark:
\begin{equation}
  |[3]_S;\,J=1,\,J_z=+1\rangle \equiv |S\rangle = \frac{1}{\sqrt{2}}\left(
  \uparrow\uparrow\uparrow\downarrow - \uparrow\uparrow\downarrow\uparrow
  \right).
  \label{eq:spin-wf}
\end{equation}
Since $\hat\mu$ is diagonal in the product basis, each term gives
$\hat\mu=\sum_i\mu_i\sigma_{zi}$,  where $\sigma_{zi}=+1\,(-1)$ for spin up (down)  with $\mu_{\bar q}=-\mu_q$ for antiquarks.
\begin{align}
\langle uu\bar u\bar d\uparrow\uparrow\uparrow\downarrow|\sum_i\mu_i\sigma_{zi}|uu\bar u\bar d\uparrow\uparrow\uparrow\downarrow\rangle &= \mu_u+\mu_u-\mu_u+\mu_d=\mu_u+\mu_d \\
\langle uu\bar u\bar d\uparrow\uparrow\downarrow\uparrow|\sum_i\mu_i\sigma_{zi}|uu\bar u\bar d\uparrow\uparrow\downarrow\uparrow\rangle &= \mu_u+\mu_u+\mu_u-\mu_d=3\mu_u-\mu_d \\[4pt]
\langle uu\bar d\bar u\uparrow\uparrow\uparrow\downarrow|\sum_i\mu_i\sigma_{zi}|uu\bar d\bar u\uparrow\uparrow\uparrow\downarrow\rangle &= \mu_u+\mu_u-\mu_d+\mu_u=3\mu_u-\mu_d \\
\langle uud\bar u\uparrow\uparrow\downarrow\uparrow|\sum_i\mu_i\sigma_{zi}|uu\bar d\bar u\uparrow\uparrow\downarrow\uparrow\rangle &= \mu_u+\mu_u+\mu_d-\mu_u=\mu_u+\mu_d \\[4pt]
\langle us\bar d\bar s\uparrow\uparrow\uparrow\downarrow|\sum_i\mu_i\sigma_{zi}|us\bar d\bar s\uparrow\uparrow\uparrow\downarrow\rangle &= \mu_u+\mu_s-\mu_d+\mu_s=\mu_u+2\mu_s-\mu_d \\
\langle us\bar d\bar s\uparrow\uparrow\downarrow\uparrow|\sum_i\mu_i\sigma_{zi}|us\bar d\bar s\uparrow\uparrow\downarrow\uparrow\rangle &= \mu_u+\mu_s+\mu_d-\mu_s=\mu_u+\mu_d \\[4pt]
\langle us\bar s\bar d\uparrow\uparrow\uparrow\downarrow|\sum_i\mu_i\sigma_{zi}|us\bar s\bar d\uparrow\uparrow\uparrow\downarrow\rangle &= \mu_u+\mu_s-\mu_s+\mu_d=\mu_u+\mu_d \\
\langle us\bar s\bar d\uparrow\uparrow\downarrow\uparrow|\sum_i\mu_i\sigma_{zi}|us\bar s\bar d\uparrow\uparrow\downarrow\uparrow\rangle &= \mu_u+\mu_s+\mu_s-\mu_d=\mu_u+2\mu_s-\mu_d \\[4pt]
\langle su\bar d\bar s\uparrow\uparrow\uparrow\downarrow|\sum_i\mu_i\sigma_{zi}|su\bar d\bar s\uparrow\uparrow\uparrow\downarrow\rangle &= \mu_s+\mu_u-\mu_d+\mu_s=\mu_u+2\mu_s-\mu_d \\
\langle su\bar d\bar s\uparrow\uparrow\downarrow\uparrow|\sum_i\mu_i\sigma_{zi}|su\bar d\bar s\uparrow\uparrow\downarrow\uparrow\rangle &= \mu_s+\mu_u+\mu_d-\mu_s=\mu_u+\mu_d \\[4pt]
\langle su\bar s\bar d\uparrow\uparrow\uparrow\downarrow|\sum_i\mu_i\sigma_{zi}|su\bar s\bar d\uparrow\uparrow\uparrow\downarrow\rangle &= \mu_s+\mu_u-\mu_s+\mu_d=\mu_u+\mu_d \\
\langle su\bar s\bar d\uparrow\uparrow\downarrow\uparrow|\sum_i\mu_i\sigma_{zi}|su\bar s\bar d\uparrow\uparrow\downarrow\uparrow\rangle &= \mu_s+\mu_u+\mu_s-\mu_d=\mu_u+2\mu_s-\mu_d
\end{align}
The derived expression for the total magnetic moment is

\begin{equation}
\mu_{[8]1,+1,0} = \left(\frac{1}{2\sqrt6}\right)^2\Big[4\cdot4\mu_u + 4\cdot4\mu_u + 4\cdot(2\mu_u+2\mu_s)\Big]
\end{equation}

\begin{equation}
\mu_{[8]1,+1,0} = \frac{1}{24}\big[40\mu_u+8\mu_s\big]
\end{equation}

\begin{equation}
\boxed{\mu_{[8]1,+1,0} = \frac{5\mu_u+\mu_s}{3}}
\end{equation}

\begin{table}[tp]
\centering
\small
\caption {Magnetic moments of the light-flavor octet tetraquark states in the $\bar{3}\otimes\bar{6}$, $6\otimes 3$, and $6\otimes\bar{6}$ configurations. The $\bar{3}\otimes 3$ configuration is not included, as it gives zero magnetic moment for all octet states. The symbols $(I,I_z)$ represent isospin and its third component, whereas $Y$ signifies hypercharge. All magnetic moments are expressed in terms of the nuclear magneton $\mu_N$}.
\label{tab:magmom-all}
\renewcommand{\arraystretch}{1.3}
\begin{tabular}{cclc}
\toprule
\multicolumn{4}{r}{$J^P = 1^+$ \quad ($\bar3\otimes\bar6$)} \\
\midrule
$(I,I_z)$ & $Y$ & Expression & Value \\
\midrule
$(1,+1)$ & $0$ & $\tfrac{1}{24}\!\left[40\mu_{\bar d}+8\mu_{\bar s}\right]$ & $1.699$ \\
$(1,-1)$ & $0$ & $\tfrac{1}{24}\!\left[40\mu_{\bar u}+8\mu_{\bar s}\right]$ & $-2.876$ \\
$(\tfrac12,+\tfrac12)$ & $+1$ & $\tfrac{1}{24}\!\left[40\mu_{\bar s}+8\mu_{\bar d}\right]$ & $1.341$ \\
$(\tfrac12,-\tfrac12)$ & $+1$ & $\tfrac{1}{24}\!\left[40\mu_{\bar s}+8\mu_{\bar u}\right]$ & $0.426$ \\
$(\tfrac12,+\tfrac12)$ & $-1$ & $\tfrac{1}{24}\!\left[40\mu_{\bar d}+8\mu_{\bar u}\right]$ & $0.873$ \\
$(\tfrac12,-\tfrac12)$ & $-1$ & $\tfrac{1}{24}\!\left[40\mu_{\bar u}+8\mu_{\bar d}\right]$ & $-2.787$ \\
$(0,0)$ & $0$ & $\tfrac{1}{16}\!\left[16\mu_{\bar s}+8\mu_{\bar u}+8\mu_{\bar d}\right]$ & $0.148$ \\
$(1,0)$ & $0$ & $\tfrac{1}{48}\!\left[40\mu_{\bar u}+40\mu_{\bar d}+16\mu_{\bar s}\right]$ & $ -0.589$ \\
\midrule
\multicolumn{4}{r}{$J^P = 2^+$ \quad ($6\otimes\bar6$)} \\
\midrule
$(I,I_z)$ & $Y$ & Expression & Value \\
\midrule
$(1,+1)$ & $0$ & $\tfrac{1}{80}\!\left[56\mu_u+16\mu_{\bar u}+56\mu_{\bar d}+16\mu_d\right]$ & $1.373$ \\
$(1,-1)$ & $0$ & $\tfrac{1}{80}\!\left[56\mu_d+16\mu_u+56\mu_{\bar u}+16\mu_{\bar d}\right]$ & $-1.373$ \\
$(\tfrac12,+\tfrac12)$ & $+1$ & $\tfrac{1}{80}\!\left[56\mu_u+16\mu_{\bar u}+56\mu_{\bar s}+16\mu_s\right]$ & $1.239$ \\
$(\tfrac12,-\tfrac12)$ & $+1$ & $\tfrac{1}{80}\!\left[56\mu_d+16\mu_s+56\mu_{\bar s}+16\mu_{\bar d}\right]$ & $-0.134$ \\
$(\tfrac12,+\tfrac12)$ & $-1$ & $\tfrac{1}{80}\!\left[56\mu_s+16\mu_d+56\mu_{\bar d}+16\mu_{\bar s}\right]$ & $0.134$ \\
$(\tfrac12,-\tfrac12)$ & $-1$ & $\tfrac{1}{80}\!\left[16\mu_u+56\mu_s+56\mu_{\bar u}+16\mu_{\bar s}\right]$ & $-1.239$ \\
$(0,0)$ & $0$ & [0] & $0$ \\
$(1,0)$ & $0$ & $\tfrac{1}{160}\!\left[24\mu_u+24\mu_{\bar u}+24\mu_d+24\mu_{\bar d}+16\mu_s+16\mu_{\bar s} \right]$ & $0$ \\
\midrule
\multicolumn{4}{r}{$J^P = 1^+$ \quad ($6\otimes3$)} \\
\midrule
$(I,I_z)$ & $Y$ & Expression & Value \\
\midrule
$(1,+1)$ & $0$ & $\tfrac{1}{24}\!\left[40\mu_u+8\mu_s\right]$ & $2.876$ \\
$(1,-1)$ & $0$ & $\tfrac{1}{24}\!\left[40\mu_d+8\mu_s\right]$ & $-1.699$ \\
$(\tfrac12,+\tfrac12)$ & $+1$ & $\tfrac{1}{24}\!\left[40\mu_u+8\mu_d\right]$ & $2.787$ \\
$(\tfrac12,-\tfrac12)$ & $+1$ & $\tfrac{1}{24}\!\left[40\mu_d+8\mu_u\right]$ & $-0.873$ \\
$(\tfrac12,+\tfrac12)$ & $-1$ & $\tfrac{1}{24}\!\left[40\mu_s+8\mu_u\right]$ & $-0.426$ \\
$(\tfrac12,-\tfrac12)$ & $-1$ & $\tfrac{1}{24}\!\left[40\mu_s+8\mu_d\right]$ & $-1.341$ \\
$(0,0)$ & $0$ & $\tfrac{1}{16}\!\left[16\mu_s+8\mu_u+8\mu_d\right]$ & $-0.148$ \\
$(1,0)$ & $0$ & $\tfrac{1}{48}\!\left[40\mu_d+40\mu_u+16\mu_s\right]$ & $0.589$ \\
\bottomrule
\end{tabular}
\end{table}
In this section, we show our numerical results for the magnetic moments of the fully light flavor octet tetraquark states in the compact diquark-antidiquark picture. The following constituent masses of the light quarks are used in the present
calculations~\cite{mutuk2024unveiling} :$u$, $d$, $s$ (in GEV) are :
\begin{equation}
m_u = 0.338,\qquad
m_d = 0.350,\qquad
m_s = 0.500~\text{GeV},
\end{equation}
which gives the magnetic moments in the units of the nucleon magneton, using $\mu_q=e_q/2m_q$,
\begin{equation}
\mu_u = 1.851,\qquad
\mu_d = -0.894,\qquad
\mu_s = -0.626.
\end{equation}

\begin{figure}[ht]
    \centering
   \includegraphics[width=0.9\textwidth,height=0.8\textheight,keepaspectratio]{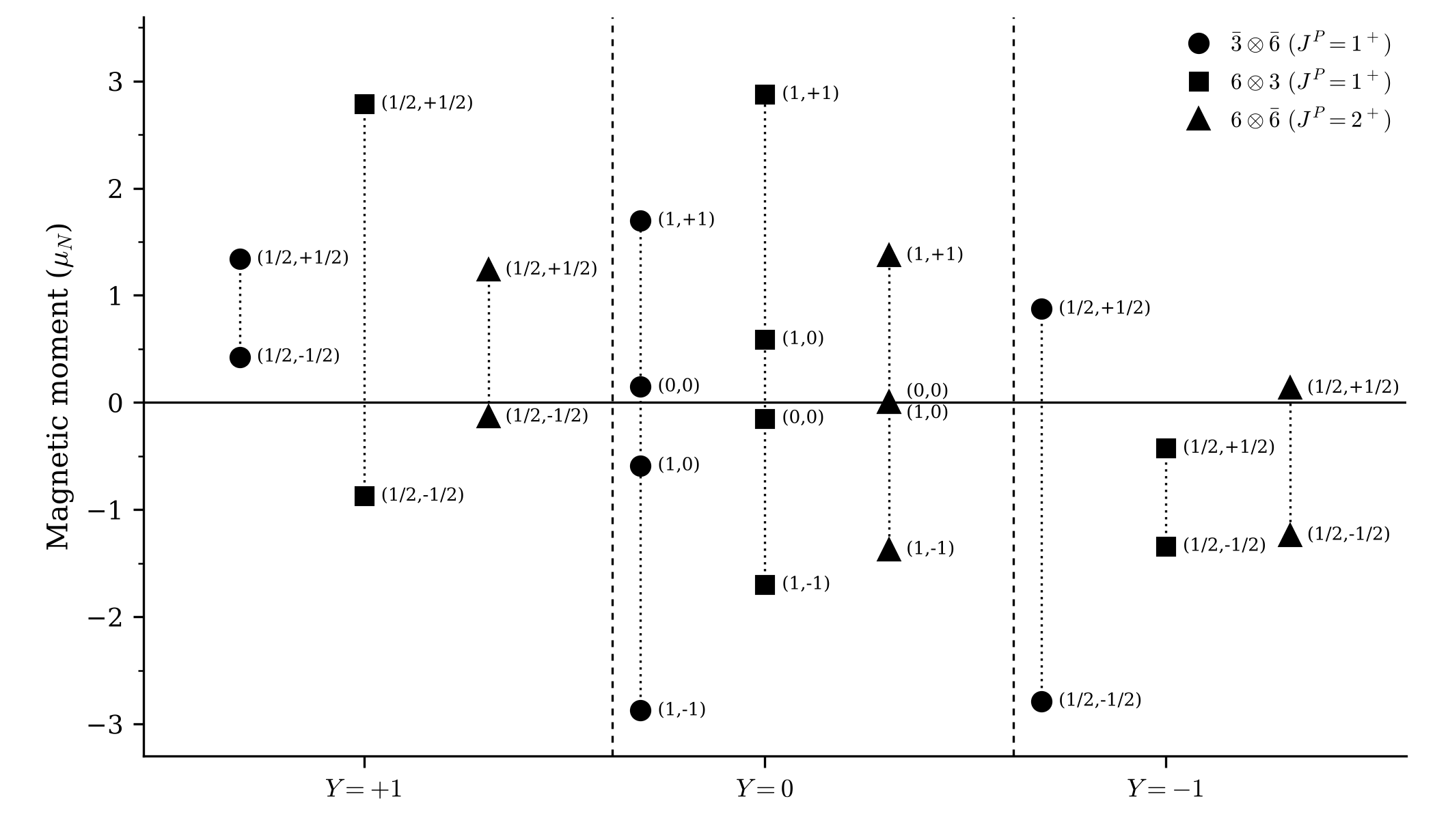}
    \caption{Magnetic moments of the light-flavor octet tetraquark states in the
$\bar{3}\otimes\bar{6}$ and $6\otimes3$ ($J^P=1^+$) and $6\otimes\bar{6}$ ($J^P=2^+$) configurations, in units of the nuclear magneton $\mu_N$. The states are labeled by $(I,I_z)$ and grouped by hypercharge $Y$. The $\bar{3}\otimes3$ ($J^P=0^+$) configuration, for which all octet magnetic moments vanish, is omitted.}
    \label{fig:magmom}
\end{figure}
The magnetic moment results in the Table~\ref{tab:magmom-all} reveal several features that provide insight into the spin--flavor structure of the tetraquark configurations. 
\begin{itemize}
\item\textbf {Separation of the two $1^+$ configurations :-} The configurations $\bar3\otimes\bar6$ and $6\otimes3$ have the same
$(I, I_z, Y)$ and $J^P$, and for $Y=0$ also the same mass, yet their magnetic
moments differ. For the charged states, both configurations give the same
sign, with magnitudes differing by a factor of $1.7$ for $I=1$ and $2.1$ for
$I=\tfrac12$; for the $(1,+1)$ state, for instance, $\mu = 1.699\,\mu_N$ in
$\bar3\otimes\bar6$ and $2.876\,\mu_N$ in $6\otimes3$. For the neutral
states, the signs are opposite, as in the $(0,0)$ state with $+0.148$ and
$-0.148\,\mu_N$. Thus, the sign of $\mu$ for a neutral $1^+$ state with $Y=0$
identifies its configuration, which neither the mass nor the quantum numbers
can do.

\item\textbf {Origin of the moment :-} Each $1^+$ configuration has one cluster of spin 1 and one of spin 0. In the spin-0 cluster the two spins are antiparallel, so their contributions cancel at $L=0$ and the moment comes entirely from the spin-1 cluster, which is the antidiquark in $\bar3\otimes\bar6$ and the diquark in $6\otimes3$. This is visible in Table~\ref{tab:magmom-all}: the coefficients of the quark moments in every $1^+$ expression add up to two, for example
$\tfrac{40}{24}+\tfrac{8}{24}$ for the $(1,+1)$ state of $6\otimes3$, which corresponds to the two constituents of the spin-1 cluster.

\item\textbf {Effect of strangeness :-} A strange antiquark lowers the moment only when it belongs to the spin-$1$ cluster, because the moments follow the hierarchy $|\mu_u|>|\mu_d|>|\mu_s|$. To see this, we compare states of the same charge, with the $Y=0$ states as reference. In $\bar{3}\otimes\bar{6}$ the leading coefficient $40/24$ multiplies $\mu_{\bar d}$ in the $(1,+1)$ state with $Y=0$ and $\mu_{\bar s}$ in the $(\tfrac12,+\tfrac12)$ state with $Y=+1$, since the strange antiquark is part of the spin-1 antidiquark. The moment therefore falls from $1.699$ to $1.341\,\mu_N$, a decrease of $21\%$. In $6\otimes3$ the strange antiquark of the $Y=+1$ states is in the spin-0 antidiquark, which does not contribute, so the leading term $40\mu_u/24$ stays the same and the moment changes only from $2.876$ to $2.787\,\mu_N$, by $3\%$. For $Y=-1$ the two configurations exchange roles. In $6\otimes3$ the leading term changes from $40\mu_d/24$ to $40\mu_s/24$, because the strange quark is now in the spin-1 diquark, and the magnitude of the moment decreases by $21\%$, from $-1.699$ to $-1.341\,\mu_N$. In $\bar3\otimes\bar6$ the leading term $40\mu_{\bar u}/24$ stays the same and the moment changes by only $3\%$, from $-2.876$ to $-2.787\,\mu_N$. A measured moment would therefore show in which cluster the strange (anti)quark is located.

\item\textbf {Charge-conjugation relation :-} The two $1^+$ configurations are also
connected by
\begin{equation}
\mu_{\bar3\otimes\bar6}(I,I_z,Y)=-\mu_{6\otimes3}(I,-I_z,-Y),
\label{eq:conj}
\end{equation}
which holds for all eight pairs of states in Table~\ref{tab:magmom-all}. For example, the $(\tfrac12,+\tfrac12,+1)$ state of $\bar3\otimes\bar6$ has $+1.341\,\mu_N$, while the $(\tfrac12,-\tfrac12,-1)$ state of $6\otimes3$ has $-1.341\,\mu_N$. Exchanging the diquark and the antidiquark is a charge conjugation: quarks become antiquarks, every constituent moment changes sign, and
$I_z$ and $Y$ change to $-I_z$ and $-Y$. The moments of the two configurations are therefore related and are not independent predictions.

\item\textbf {Dependence on electric charge :-} The moments follow the electric charge $Q=I_z+Y/2$. The charged $1^+$ states have $1.3\lesssim|\mu|\lesssim2.9\,\mu_N$, while all neutral states remain below $1\,\mu_N$. Within an isospin multiplet the moment increases with charge, as in the $I=1$ multiplet of $\bar3\otimes\bar6$, where $Q=+1$, $0$ and $-1$ give $1.699$, $-0.589$ and $-2.876\,\mu_N$. This happens because the moment of each constituent has the sign of its electric charge, since $\mu_q=e_q/2m_q$. In a charged state most of the moment comes from one constituent.
In the $(1,+1,0)$ state of $6\otimes3$, the $u$-quark term alone gives about $3.1\,\mu_N$, close to the full value of $2.876\,\mu_N$. In a neutral state the leading contributions have similar size and opposite sign, so they largely cancel. In the $(0,0,0)$ state of $\bar3\otimes\bar6$, the positive contributions of $\bar d$ and $\bar s$ are mostly cancelled by the negative contribution of $\bar u$, and only $0.148\,\mu_N$ remains. A neutral tetraquark can therefore have a nonzero moment, which comes from its internal spin--flavor structure and not from its net charge.

\item\textbf {Vanishing moments:-} In $\bar3\otimes3$ both clusters have spin zero, so $J=0$ and all eight moments vanish at $L=0$. In $6\otimes\bar6$ ($J^P=2^+$) both clusters have spin one, but the neutral $(0,0,0)$ and $(1,0,0)$ states still have zero moment. Every quark in these states is accompanied by an antiquark of the same flavor, and since $\mu_{\bar q}=-\mu_q$, their contributions cancel in pairs. In the $(1,0,0)$ state, for example, $\mu_u$ and $\mu_{\bar u}$ appear in Table~\ref{tab:magmom-all} with the same coefficient, and likewise $\mu_d$ with
$\mu_{\bar d}$ and $\mu_s$ with $\mu_{\bar s}$. A zero moment can therefore arise either from spin-zero clusters or from the cancellation of nonzero contributions of the constituents.

\item\textbf {Overall pattern in Fig.~\ref{fig:magmom}:-} The $Y=0$ column covers the widest range, from $-2.9$ to $+2.9\,\mu_N$, because it contains the charged $(1,\pm1)$ states, while the $Y=\pm1$ columns are narrower. In every column the charged states have the larger moments and the neutral states lie closer to the zero line, which is the charge dependence described above. If the circles are reflected about the zero line and $Y$ is changed to $-Y$, they fall on the squares,
which is Eq.~\eqref{eq:conj} drawn in the figure. The $6\otimes\bar6$ configuration shows the clearest difference between charged and neutral states. Both of its clusters have spin one, so all four constituents contribute to the moment. The charged states have moments of $1.2$ to $1.4\,\mu_N$ in magnitude, for example $1.373\,\mu_N$ for $(1,+1)$, where the $u$ and $\bar d$ terms add and the $\bar u$ and $d$ terms only partly cancel them. The neutral moments are at most
$0.134\,\mu_N$, nearly ten times smaller, because the quark and antiquark contributions largely cancel, as explained above. In the $1^+$ configurations this difference is much smaller, since the largest neutral moment, $0.873\,\mu_N$, is already close to the smallest charged one, $1.341\,\mu_N$.
\end{itemize}
These findings demonstrate that, in addition to the quark content and total quantum numbers of the state, the magnetic moments also depend on the arrangement of quarks and antiquarks within the diquark–antidiquark picture. The magnetic moments of the two $1^+$ configurations are distinct, despite the fact that they have the same masses and quantum numbers. Thus, magnetic moments are a useful tool for distinguishing the underlying structures. The neutral states, whose moments come from a near cancellation of large contributions, are the most sensitive to the choice of the constituent quark masses. These predictions could also be tested by lattice QCD calculations in background electromagnetic fields. The present framework can also be extended to orbital excitations and to radiative transitions between the $1^+$ and $2^+$ states.\\
Since the magnetic moments of fully light tetraquarks have not been evaluated
systematically in the compact diquark--antidiquark picture, the present study
provides the magnetic moments of the eight octet states in each of the four configurations $\bar3\otimes3$, $\bar3\otimes\bar6$, $6\otimes3$, and
$6\otimes\bar6$. These predictions can serve as a reference for future theoretical studies and, if such states are observed, for comparison with experiment.
\begin{figure}[t]

\label{fig:mm}
\end{figure}

\section{Summary}
\label{sec:summary}
Several exotic hadron candidates were reported in recent experiments. In the fully light sector, a number of possible candidates were discussed, but none of them was established as a tetraquark \cite{navas2024review}. Among the various properties of these states, we considered the masses and the magnetic moments, since their predictions can help guide future experimental searches for fully light tetraquarks. The mass gives the position of a state in the spectrum, whereas the magnetic moment is sensitive to the spin and charge of its constituents and therefore probes its internal structure. Our analysis focused on the ground state, with orbital angular momentum $L=0$ and a symmetric spatial wave function. The allowed color, spin, and flavor configurations were classified using Young tableaux in the SU(6) spin--flavor framework. Since the total wave function should be antisymmetric allows only four diquark--antidiquark configurations, $\bar3\otimes3$, $\bar3\otimes\bar6$, $6\otimes3$, and $6\otimes\bar6$, with total spins $S=0$, $1$, and $2$. The GR parameters used to obtained masses were determined by MCMC fit on 41 baryon masses that reproduces the masses to within an intrinsic scatter of about $20$~MeV. The masses of all the four octet states for $S=0$, $1$, and $2$ are found to lie between 1219 and 1607 MeV, with the strange-content term producing the largest mass splitting. Since the mass formula depends on $(S, I, Y)$, which are the same for a state and its antiparticle, charge-conjugate states have the same mass. Therefore,
the magnetic moments, which depend on the spin--flavor structure and electric
charges of the constituent quarks, are calculated to reveal the internal structure of these states. In particular, the two $J^P=1^+$ configurations, which have the same mass for $Y=0$, can be distinguished by the opposite signs of their magnetic moments for neutral states. Extending this work to the decuplet multiplets would provide a broader view of the light tetraquark spectrum. These predictions may shed light on the properties of fully light tetraquark in future studies, as the predicted masses indicate where such states are most likely to be found, and the predicted magnetic moments can help to determine their internal configuration once they are identified.
\clearpage
\bibliography{references}

\end{document}